\documentclass[%
reprint,
 amsmath,amssymb,
 aps,
]{revtex4-2}

\usepackage{graphicx}% Include figure files
\usepackage[justification=justified,singlelinecheck=false]{caption}
\usepackage{subcaption} 
\usepackage{dcolumn}% Align table columns on decimal point
\usepackage{bm}% bold math
\usepackage[normalem]{ulem} 
\usepackage{hyperref}
\usepackage{xcolor}
\usepackage{tabularx}
\usepackage{booktabs}

\makeatletter
\renewcommand{\@makecaption}[2]{%
  \par\vskip\abovecaptionskip
  \begingroup
  \small\rmfamily
  \leftskip=0pt\rightskip=0pt\parfillskip=0pt plus 1fil
  \noindent #1: #2\par
  \endgroup
  \vskip\belowcaptionskip\relax
}
\makeatother
\begin{document}

\preprint{APS/123-QED}

% \title{Normative Theory of Continuous Foraging Decisions}% Force line breaks with \\
\title{Mechanistic Theory of Foraging on a Continuous Resource Landscape}
\thanks{
Correspondence should be addressed to Ahmed El Hady: ahmed.el-hady@uni-konstanz.de}%

\author{Lisa Blum Moyse}
\affiliation{ 
 Centre for the Advanced Study of Collective Behaviour, University of Konstanz, Konstanz, Germany}
\author{Albin Salazar}%
\affiliation{ 
 Centre for the Advanced Study of Collective Behaviour, University of Konstanz, Konstanz, Germany}
\author{Zachary Kilpatrick}
\affiliation{Department of Applied Mathematics, University of Colorado, Boulder}
\author{Ahmed El Hady}
\affiliation{Department of Collective Behavior, Max Planck Institute of Animal
Behavior, Konstanz, Germany}
\affiliation{ 
 Centre for the Advanced Study of Collective Behaviour, University of Konstanz, Konstanz, Germany}

% \collaboration{MUSO Collaboration}%\noaffiliation

%  \homepage{http://www.Second.institution.edu/~Charlie.Author}
% \affiliation{
%  Second institution and/or address\\
%  This line break forced% with \\
% }%
% \affiliation{
%  Third institution, the second for Charlie Author
% \affiliation{%
%  Authors' institution and/or address\\
%  This line break forced with \textbackslash\textbackslash
% }%

% \collaboration{CLEO Collaboration}%\noaffiliation

\date{\today}% It is always \today, today,

\begin{abstract}
Food resources are often not found in neat, separate patches but vary continuously in space, with richer and poorer places, which animals sense through noisy cues. A mechanistic link between the cognitive process that drives an animal’s movement decisions and how it budgets its time across a continuous resource landscape is still missing. Here we develop an analytically tractable model in which an animal accumulates noisy evidence about the local resource gradient, commits to a movement direction when a decision threshold is reached, takes a step, and starts again. We show that the cognitive parameters of the decision; the threshold, the noise of the evidence, and the step length, set how the animal uses space. For small steps the process reduces to an effective advection-diffusion, with a drift along the resource gradient, and the use of space follows a Boltzmann-like law of the resources. Its selectivity combines the three parameters and also sets the exploration diffusivity. Selectivity has a cost: a more selective animal concentrates on the richest places but takes longer to leave a local maximum, so the best selectivity depends on the time available for foraging. The effective diffusion connects the model to chemotaxis, at the scale of individual movement, and the Boltzmann law to resource selection functions, at the scale of habitat use. These results extend to foragers that deplete the resources they share and to two-dimensional landscapes, and the theory agrees with simulations of the model. We finish by giving a concrete experimental example, a channel with several odor sources in which a \emph{Drosophila} larva is released at a chosen position, and show how the parameters of the decision process can be identified from tracks. The model gives a cognitive interpretation of how animals use a foraging landscape, and its predictions (the use of space, the time spent at resource peaks, and their dependence on the time available) can be tested with tracking data.
\end{abstract}

\maketitle
\section{Introduction}
Foraging is a fundamental behavior performed by all animals to survive. A great number of foraging models have dealt with the scenario where the environment is partitioned into discrete resources, conventionally called patches. Patch foraging has been the subject of many theoretical and experimental studies. Classical foraging theory asks how long an animal should stay in a resource-rich place before leaving it. Its central result, the marginal value theorem, states that an animal should leave when its rate of intake falls to the average rate of the environment~\cite{Charnov1976,StephensKrebs1986,Stephens2007}, and related ideas describe how groups distribute themselves over resources~\cite{FretwellLucas1970,GiraldeauCaraco2000}. Mechanistic models have been developed to account for the decision strategies that animals might employ in environments with different statistics. Models employing either a reinforcement learning algorithm~\cite{Constantino2015} or an evidence accumulation mechanism~\cite{Davidson2019,Kilpatrick2021,Bidari2022,BlumMoyse2025a,BlumMoyse2025b} have been used to account for patch-leaving decisions. Such evidence accumulation models build on perceptual decision-making, in which choices are made by integrating noisy evidence until a bound is reached~\cite{Ratcliff1978,Bogacz2006,GoldShadlen2007,RatcliffMcKoon2008,Shadlen2016,Ratcliff2016,Hanks2017}. This last framework is particularly interesting because it is supported by behavioral and neural evidence. In perceptual tasks the drift-diffusion model reproduces the accuracy and response times of humans and animals, and neural recordings show firing rates that ramp like an accumulated signal and reach a common level at the choice~\cite{Shadlen2001,Roitman2002}.
 
Patch foraging represents only a subset of the foraging problems an animal faces in its environment. Often the environment cannot be partitioned into patches and varies continuously in space, as in a resource gradient or an odor plume. By continuous foraging we refer to the search and use of resources in a non-patchy environment, with a continuum or a non-trivial spatio-temporal gradient of resources~\cite{Nathan2008}. Several approaches address this situation. Chemotaxis and phototaxis describe how cells or microorganisms climb gradients~\cite{KellerSegel1971,BergPurcell1977,Mattingly2021}. In small organisms such as the nematode \emph{C. elegans}, foraging has been shown to follow an information-maximizing strategy~\cite{Calhoun2014}. Infotaxis describes how a searcher can locate a source with noisy, intermittent cues~\cite{Vergassola2007}. In social insects the gradient is itself built by the foragers, as trail pheromones are deposited, reinforced and evaporate, so the searchers shape the landscape they follow through stigmergy~\cite{Grasse1959,Deneubourg1990,Czaczkes2015}. At the scale of foraging animals, models of continuous foraging exist, in which the animal searches with a perceptual range and gathers information in a dynamic landscape through an advection-diffusion description~\cite{faganPerceptualRangesInformation2017}, or follows composite search rules based on non-directional cues~\cite{noltingCompositeRandomSearch2015}, within the theory of intermittent search and information-based strategies~\cite{Benichou2011,Hein2015}.
 
At the scale of habitats and populations, other models have described space use with resource and step selection functions, in which the probability of using a place or a step is proportional to an exponential function of environmental covariates~\cite{Manly2002,Fortin2005,Avgar2016,Michelot2019,Fieberg2021}. Recent work has shown how such selection functions scale up to patterns of space use, through simulations~\cite{Signer2024}, through the eigendecomposition of the matrix of movement probabilities~\cite{Rogers2025}, and through diffusion-taxis equations~\cite{PottsSchlagel2020,Potts2023}, with extensions to non-linear and individual-specific effects~\cite{Klappstein2024,Chatterjee2024}, and to mechanistic step selection models in which the direction of a step is weighted by the quality of the destination~\cite{Potts2014}, building on the mechanistic description of movement by advection-diffusion~\cite{Turchin1998,OkuboLevin2001,MoorcroftLewis2006,Borger2008}. In grazing ecosystems, models couple the movement of herbivores to the vegetation that they eat, with foraging rules that depend on plant density~\cite{Ge2022}. In all these approaches the movement rule or its coefficients are assumed or fitted, not derived from an underlying cognitive process. In particular, it is not clear what the coefficient of a selection function means in terms of the animal's cognition, nor what its exponential form implies for the dynamics of foraging: how long the animal stays at a good place and how much it explores. What is missing is a link between the parameters of a decision process and the statistics of the animal's use of space. Our model aims to fill this gap.
 
We build our study on two assumptions.
 
The first is that the decision process is underpinned by perceptual decision-making, as described in the first paragraph: the foraging animal accumulates sensory evidence about the direction of increasing resources until it commits to a choice between alternatives.
 
Our second assumption is that the animal moves in a stop-and-go manner, so that each decision cycle corresponds to one physical step. In our model the end of the evidence accumulation triggers a step of length $h$, and the decision variable is then reset.
 
Our model is the continuous-space counterpart of the framework of Davidson and El Hady~\cite{Davidson2019}, where evidence accumulation drives the decision to leave a food patch. Here it drives where to go inside a continuous food landscape. The evidence cited above comes from perceptual tasks. Applying it to foraging is a hypothesis, which our framework makes testable.
 
\begin{figure*}[!t]
    \includegraphics[width=0.9\linewidth]{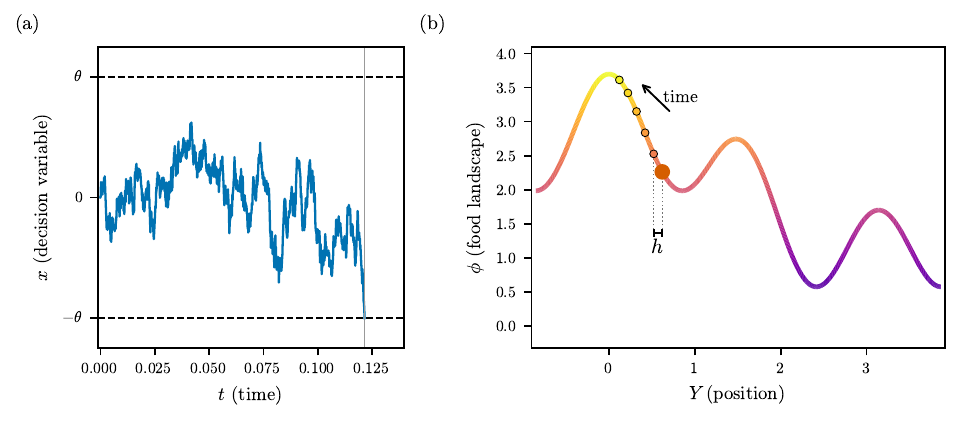}
    \caption{\textbf{Foraging model in a continuous food landscape.} (a) Decision variable $x$ during one decision cycle (an example of a long cycle): $x$ drifts with the resource gradient until it reaches a boundary $\pm\theta$ (dashed horizontal lines), which triggers a move towards the left $(Y\xleftarrow{} Y-h)$ or towards the right ($Y\xleftarrow{} Y+h$). (b) Multi-well food landscape $\phi$ with three peaks. Successive positions of the animal
(markers, starting from the large red dot) are separated by the step $h$; here the animal climbs toward the
higher resource density location.}
\label{fig:intro}
\end{figure*}

Here we develop a simple model that contains the link between the decision process and the use of space (Fig.~\ref{fig:intro}). A decision variable accumulates the local resource gradient, with noise, inside a window; when it reaches an edge of the window the animal steps in that direction, and the variable is reset. The model has three parameters, the threshold $\theta$ (how much evidence the animal needs before it moves), the diffusion coefficient $D$ of the evidence (how noisy its perception is) and the step $h$ (how far it moves), and a food landscape with several local maxima. We show that (i) the time the animal spends at a place grows exponentially with the resource there (a Boltzmann-like law), with a selectivity $\beta=\theta/(Dh)$ that measures how reliably the animal chooses uphill (its threshold relative to the noise) per unit of step length; (ii) choosing well and leaving in time trade off, so that the optimal threshold depends on how long the animal has; (iii) for small steps the whole process reduces to a diffusion with drift whose exploration diffusivity is linked to the selectivity; (iv) these results extend to resources depleted by a group of foragers and to two dimensions; and (v) in a channel experiment with several odor sources, the threshold and the noise of the evidence can be identified from the tracks of a \emph{Drosophila} larva.

\section{Methods}

Table~\ref{tab:notation} lists the symbols. We first define the model and then give the theory used for each figure, citing standard results where we rely on them. The Python code that produces every figure is provided with the paper.

\begin{table*}[!t]
\centering\small
\centerline{\vbox{\tabskip=0pt
\halign{\strut#\hfil&\hskip6pt\vtop{\hsize=0.30\textwidth\raggedright\strut#\strut}\hskip18pt&\strut#\hfil&\hskip6pt\vtop{\hsize=0.30\textwidth\raggedright\strut#\strut}\cr
\noalign{\hrule height 0.8pt\vskip 3pt}
Symbol & Definition & Symbol & Definition\cr
\noalign{\vskip 2pt\hrule height 0.5pt\vskip 2pt}
\textbf{Space and landscape} &  & \textbf{Use of space} & \cr
$Y$ & Position & $P$ & Density of the position\cr
$Y_0$ & Release position & $\nu_{\rm eff}$ & Effective drift, $\mu\,\phi'$\cr
$h$ & Step length & $D_{\rm eff}$ & Exploration diffusivity (diffusion coefficient of position), $Dh^2/\theta^2$\cr
$\phi$ & Food landscape & $\beta$ & Selectivity, $\theta/(Dh)$\cr
$b$ & Valley depth & $\mu$ & Mobility, $h/\theta=\beta D_{\rm eff}$\cr
$Y_{\min}$, $Y_{\max}$ & Reflecting ends of the domain (outer valley floors) & $\Omega$ & Foraging success\cr
\textbf{Decision process} &  & $\phi_{\rm eff}$ & Effective landscape, $\partial_Y\phi_{\rm eff}=\nu_{\rm eff}$\cr
$x$ & Decision variable (evidence) & \textbf{Depletion} & \cr
$D$ & Diffusion coefficient of the evidence & $\phi_0$ & Initial (undepleted) landscape\cr
$\theta$ & Decision threshold & $c$, $\gamma$ & Consumption, recovery rate\cr
$\pi_\pm$ & Probability of stepping to $Y\pm h$ & $G$ & Depletion kernel (Gaussian, range $\ell$) \cr
$T$ & Mean residence time & $g$ & Depletion strength, $c/\gamma$\cr
$\Delta Y$ & Displacement in one cycle & \textbf{Channel experiment} & \cr
 &  & $Y_{\rm rich}$, $Y_{\rm sec}$, $Y_{\rm end}$ & Richest site, second richest site, reflecting end\cr
 &  & $\mathcal T$ & Mean time to the richest site\cr
 &  & $\Pi_{\rm rich}$ & Probability to reach the richest site first\cr
\noalign{\vskip 2pt\hrule height 0.8pt}
}}}
\caption{\textbf{Notation.} Symbols of the model, grouped by the landscape and the movement, the decision process, the use of space, the depletion of the resource and the channel experiment. The quantities are written without their dependence on the position $Y$ or on the time $t$. The effective quantities $\nu_{\rm eff}$, $D_{\rm eff}$ and $\mu$ are the small-$h$, small-$\theta$ values.}
\label{tab:notation}
\end{table*}

\subsection{Computational model}

\paragraph{Environment: a continuous food landscape.}
The animal moves in a landscape of resource density $\phi(y)$. Unless stated otherwise we use the multi-well landscape
\begin{equation}
\phi(y)=2+\cos y+b\cos 4y,
\label{eq:landscape}
\end{equation}
which has three resource peaks of decreasing height, separated by valleys (Fig.~\ref{fig:intro}b). The animal is confined to the three wells between the outer valley floors, with reflecting ends ($Y_{\min}\approx-0.85$ and $Y_{\max}\approx3.87$). These ends are a choice, not a period of the cosines. Foragers start at one of the two richest peaks. The parameter $b$ controls the depth of the valleys.

\paragraph{Evidence accumulation and movement.}
The animal is at position $Y$. During one decision cycle the position is frozen and a decision variable $x$ (the evidence), which starts at zero, obeys
\begin{equation}
dx = \phi'(Y+x)\,dt + \sqrt{2D}\,dW, \qquad x\in[-\theta,\theta],
\label{eq:x}
\end{equation}
where $W$ is a Wiener process. The drift is the resource gradient at the place that the animal currently samples, $Y+x$ (so $\theta$ also sets the sensory range), and $D$ is the diffusion coefficient of the evidence, which measures how noisy the perception of the gradient is. It is not the diffusion coefficient of the animal's position, which we call $D_{\rm eff}$ below. When $x$ reaches $+\theta$ (resp. $-\theta$) the animal steps to $Y+h$ (resp. $Y-h$), $x$ is reset to zero and a new cycle starts (Fig.~\ref{fig:intro}a).

This is a drift-diffusion decision model~\cite{Ratcliff1978,Bogacz2006} in which the evidence is the resource gradient and the decision is a movement; the same architecture was used for patch leaving in Refs.~\cite{Davidson2019,Kilpatrick2021,BlumMoyse2025a}. A cycle has two outcomes that matter: the probability $\pi_\pm(Y)$ of stepping to $Y\pm h$, and the mean residence time $T(Y)$ at $Y$. In all figures the step length is $h=0.1$ and the threshold $\theta$ is the main control parameter; unless stated otherwise $D=0.5$ and $b=0.7$ (Appendix~\ref{app:sim}).

\paragraph{Resource depletion.}
To study foragers that consume what they follow, the resource is a field $\phi(y,t)$ that is removed near each forager and recovers toward its initial density $\phi_0$,
\begin{equation}
\partial_t \phi=-\gamma\,(\phi-\phi_0)-c\,\phi\,G\big(y-Y(t)\big),
\label{eq:depletion}
\end{equation}
where $\gamma$ is the recovery rate, $c$ the consumption rate, and $G(u)=\frac{e^{-u^2/2\ell^2}}{\sqrt{2\pi}\,\ell}$ a normalized Gaussian kernel of range $\ell$. The forager removes a fraction of the resource that is present, so that $\phi$ remains positive. The ratio $g=c/\gamma$ of the consumption rate to the recovery rate is the depletion strength: it measures how strongly the resource is lowered where the foragers are, and $g=0$ means that foraging removes no resource, so the landscape is fixed in time, $\phi=\phi_0$. For many foragers sharing the landscape the removal terms of all foragers add up. This is a minimal model of consumption and recovery: the removal is proportional to the resource present and to the density of foragers, as in chemotaxis-consumption systems~\cite{Lankeit2023}, whereas models of foragers on a lattice consider resource that is consumed without recovery~\cite{Benichou2016,Grebenkov2022}.

\paragraph{2D landscape.}
In two dimensions the landscape is built from the same profile on both axes,
\begin{equation}
\phi(y_1,y_2)=\tfrac12\big[\phi_{\rm 1D}(y_1)+\phi_{\rm 1D}(y_2)\big],
\label{eq:landscape2d}
\end{equation}
where $\phi_{\rm 1D}$ is the profile of Eq.~\eqref{eq:landscape}, with $y_1$ and $y_2$ the two axes. It has nine resource peaks, the richest at the origin, and the animal is confined to the square between the outer valley floors by reflecting walls. The decision variable $x$ is a vector of $\mathbb R^2$ in the disk $|x|<\theta$ and obeys $dx=\nabla\phi(Y+x)\,dt+\sqrt{2D}\,dW$. The animal leaves the disk at the exit point $\theta\,n(\alpha)$, with $n=(\cos\alpha,\sin\alpha)$, and steps a distance $h$ in the direction $\alpha$ of the exit point, to $Y+h\,n(\alpha)$.

\paragraph{Channel experiment.}
To connect the model with an experiment we consider a one-dimensional set-up with a \emph{Drosophila} larva crawling in a straight agar channel with a wall at each end (Fig.~\ref{fig:corridor}a). Narrow agarose channels keep larvae crawling along a line~\cite{Heckscher2012,Sun2016}. Odor sources of different strengths placed along the channel, as in multiple-source gradient assays~\cite{Asahina2009}, produce an odor landscape with the shape of Eq.~\eqref{eq:landscape}: the strongest source defines the richest site and a weaker one the second richest site. We assume that the odor is not smoothed out between the sources, and the profile can be measured, for example by infrared absorbance~\cite{Asahina2009}. Here $\phi$ is the attractiveness of the odor, which the larva follows as it would follow resources. The larva does not consume the sources or the agar, so the landscape is static during a trial. The larva is released at a chosen position $Y_0$ between the two sites and filmed from above until it reaches a source. The position $Y$ is that of the head, which is where the larva samples the odor~\cite{Davies2015}, and the decision window of width $2\theta$ is centered on it. Two quantities are recorded: the time $\mathcal T$ to reach the richest site, and the probability $\Pi_{\rm rich}$ that the richest site is reached before the second richest site. The decision variable $x$ is not observed; only the position of the larva is tracked. The richest source, next to the left wall, is absorbing: the trial ends when the larva reaches it (and for the $\Pi_{\rm rich}$ figure, when it reaches the second richest source). The right wall, at $Y=3$, is therefore the only reflecting boundary. This experiment is a variation of the closed arena studied above, where the animal is tracked for a long time and the distribution of positions and the decisions are measured (Fig.~\ref{fig:decision}): here the larva is released at a chosen position and the trial ends at the sources.

\subsection{Analytical methods}

We describe the theory figure by figure.

\begin{figure*}[t!]
\centering
\includegraphics[width=0.9\textwidth]{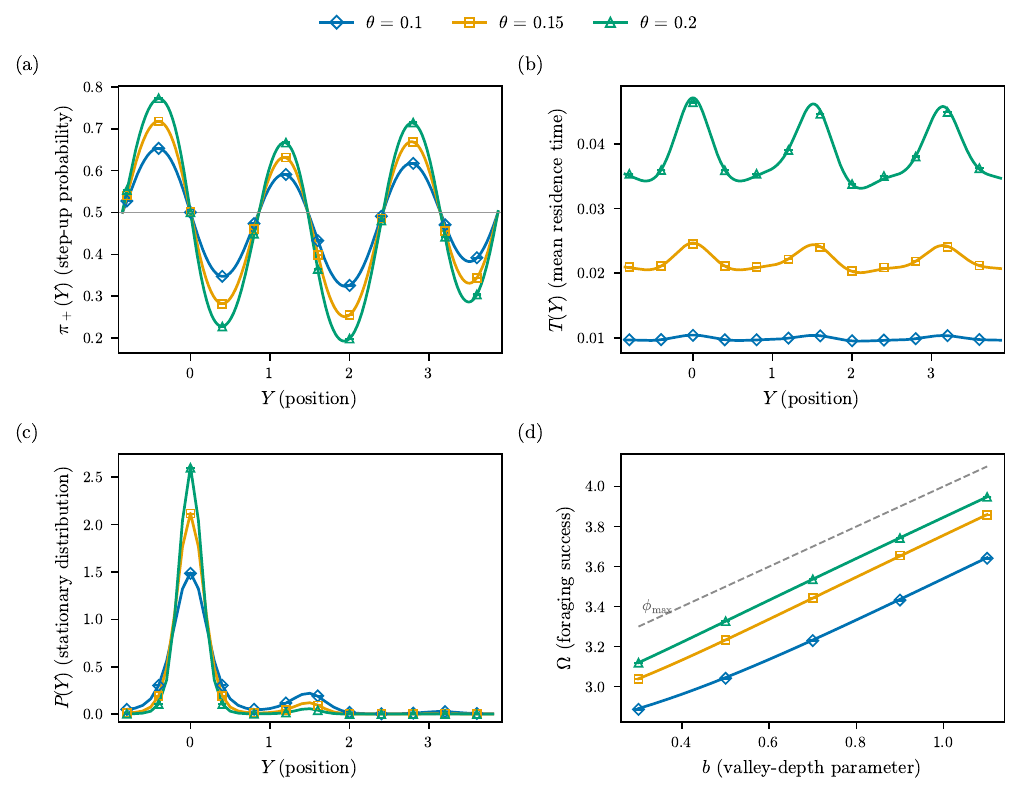}
\caption{\textbf{Decisions, residence time, use of space and foraging success.} (a) Probability $\pi_+(Y)$ of stepping toward larger $Y$. (b) Mean residence time $T(Y)$. (c) Stationary distribution $P(Y)$ of the position. (d) Stationary foraging success $\Omega$ as a function of the valley-depth parameter $b$; the dashed line is the maximum of the resource. All panels are for three thresholds $\theta$; the other parameters ($D$, $h$ and $b$) are given in Appendix~\ref{app:sim}. Lines correspond to the theory and markers to numerical simulations. Error bars are standard errors and are smaller than the markers in most cases.}
\label{fig:decision}
\end{figure*}

\paragraph{Decisions, residence time and use of space (Fig.~\ref{fig:decision}).}
The theory lines of Fig.~\ref{fig:decision} use the exact decision chain, without any approximation on the step or the threshold. At a position $Y$ the decision variable of Eq.~\eqref{eq:x} is a one-dimensional diffusion with drift $\phi'(Y+x)$ and diffusion coefficient $D$, which leaves the window $[-\theta,\theta]$ at $\pm\theta$ with probability $\pi_\pm(Y)$; the mean exit time, irrespective of the side, is $T(Y)$. Their expressions follow from the scale density $s$, the speed density $m$ and the integrals $S_\pm$~\cite{Karlin1981,Gardiner2009,Redner2001},
\begin{equation}
\begin{gathered}
s(u)=\exp\bigg(-\frac{\phi(Y+u)-\phi(Y)}{D}\bigg),\qquad m(u)=\frac{1}{D\,s(u)},\\
S_+(u)=\int_{-\theta}^{u}s(v)\,dv, \qquad S_-(u)=\int_{u}^{\theta}s(v)\,dv.
\end{gathered}
\label{eq:scale}
\end{equation}
The scale density $s$ is large where the resource is poorer than at $Y$, so that exits toward richer places are favored, and the speed density $m$ weights each position by the time spent there. The exit probabilities and the mean residence time, which is the mean duration of a decision cycle, are
\begin{equation}
\pi_\pm=\frac{S_\pm(0)}{S_+(\theta)},
\label{eq:pi}
\end{equation}
\begin{equation}
T=\frac{S_-(0)\,J_-+S_+(0)\,J_+}{S_+(\theta)},
\label{eq:T}
\end{equation}
with the two integrals $J_-=\int_{-\theta}^{0}S_+(u)\,m(u)\,du$ and $J_+=\int_{0}^{\theta}S_-(u)\,m(u)\,du$. The gradient changes across the window, and we evaluate these expressions numerically for each position (Sec.~\ref{sec:m-num}). Because cycles are independent given the position, on the lattice $Y=kh$ the position is a birth-death chain with step probabilities $\pi_\pm(Y)$ and holding time $T(Y)$~\cite{Karlin1981}. Its stationary law over jumps, $\psi(Y)$, satisfies detailed balance, $\psi(Y)\,\pi_+(Y)=\psi(Y+h)\,\pi_-(Y+h)$, so that
\begin{equation}
\psi(Y)=\psi(0)\prod_{Y'=h}^{Y}\frac{\pi_+(Y'-h)}{\pi_-(Y')}
\label{eq:psi}
\end{equation}
and the stationary distribution of the position is the law over jumps weighted by the mean duration $T(Y)$ of each visit, so that $P(Y)$ is the long-run fraction of time spent at $Y$,
\begin{equation}
P(Y)=\frac{\psi(Y)\,T(Y)}{\sum_{Y'}\psi(Y')\,T(Y')}
\label{eq:P-exact}
\end{equation}
The lattice runs between the outer valley floors, with reflecting ends. The foraging success is the mean resource at the position of the animal,  averaged over time,
\begin{equation}
\Omega=\sum_Y\phi(Y)\,P(Y).
\label{eq:omega}
\end{equation}

For the other figures we use the description that holds for a small step $h$ and a small threshold $\theta$, in which the position of the animal is a diffusion with a drift (derived in Appendix~\ref{app:diffusion}). These figures test it against simulation.

\paragraph{Diffusion description.}\label{sec:m-eff}
For a small threshold the gradient is nearly constant across the decision window, and for a small step the position changes slowly compared with the scale of the landscape. The gradient $\phi'$ is then constant in the window and the classical results for a drift-diffusion process~\cite{Bogacz2006} give $\pi_+=1/(1+e^{-\theta\phi'/D})$ and $T=(\theta/\phi')\tanh[\theta\phi'/(2D)]$. The exact expressions, with the variation of the gradient across the window, are Eqs.~\eqref{eq:pi} and \eqref{eq:T}. The position then behaves as a diffusion with a drift, and the theory lines of Figs.~\ref{fig:effective} to~\ref{fig:corridor} are this approximation. The mean displacement per unit of time is the effective drift $\nu_{\rm eff}=h(\pi_+-\pi_-)/T=\mu\,\phi'$, where $\mu=h/\theta$ is the mobility, and the position has the effective diffusion coefficient $D_{\rm eff}=Dh^2/\theta^2$ (Appendix~\ref{app:diffusion}). The stationary distribution is the Boltzmann distribution
\begin{equation}
P(Y)=\frac{e^{\beta\phi(Y)}}{\int_{Y_{\min}}^{Y_{\max}} e^{\beta\phi(Y')}\,dY'},\qquad \beta=\frac{\theta}{Dh},
\label{eq:boltzmann}
\end{equation}
where the selectivity $\beta$ plays the role of the inverse temperature of a softmax choice. At finite time the position follows the advection-diffusion (Fokker-Planck) equation~\cite{Gardiner2009}, the classical small-step limit of a biased random walk~\cite{Patlak1953,OkuboLevin2001,Potts2023}, with the effective drift $\nu_{\rm eff}(Y)$ and the effective diffusion coefficient $D_{\rm eff}$ that follow from the decision process,
\begin{equation}
\partial_t P(Y,t)=-\partial_Y\big[\nu_{\rm eff}(Y)\,P(Y,t)\big]+D_{\rm eff}\,\partial_Y^2 P(Y,t).
\label{eq:effective}
\end{equation}
For a given evidence noise $D$, the three quantities $\beta$, $\mu$ and $D_{\rm eff}$ are tied by $\mu=\beta D_{\rm eff}$ and $\beta^2D_{\rm eff}=1/D$, and all depend only on the ratio $\theta/h$.

\emph{Effective landscape (Fig.~\ref{fig:effective}a).} The drift is the gradient of an effective landscape, $\nu_{\rm eff}(Y)=\partial_Y\phi_{\rm eff}(Y)$, which is defined up to a constant that we fix so that $\phi_{\rm eff}$ and $\phi$ have the same mean over $Y$. Since $\nu_{\rm eff}=\mu\,\phi'$, for small steps $\phi_{\rm eff}-\langle\phi\rangle=\mu\,(\phi-\langle\phi\rangle)$, which is the theory line: the effective landscape is the true one for $\mu=1$ ($\theta=h$) and is flattened by the factor $\mu$ when the threshold is larger than the step. We measured $\nu_{\rm eff}(Y)$ in the simulations by starting many single cycles at fixed positions and recording the displacement and the duration of each cycle, and took $\nu_{\rm eff}=\langle\Delta Y\rangle/\langle T\rangle$, where $\Delta Y=\pm h$ is the displacement of $Y$ in one cycle, $T$ is the duration of the cycle and $\langle\cdot\rangle$ is the mean over the cycles that start at the same position. This is the exact drift $h(\pi_+-\pi_-)/T$ of Eq.~\eqref{eq:renewal}.

\emph{Foraging success (Fig.~\ref{fig:effective}b,c).} The foraging success is the mean resource at the position of the animal, $\Omega=\int_{Y_{\min}}^{Y_{\max}}\phi(Y)\,P(Y)\,dY$ at stationarity and $\Omega(t)=\int_{Y_{\min}}^{Y_{\max}}\phi(Y)\,P(Y,t)\,dY$ at time $t$. At stationarity we use the Boltzmann law of Eq.~\eqref{eq:boltzmann}, which is the stationary state of Eq.~\eqref{eq:effective}. At finite time we solve Eq.~\eqref{eq:effective} numerically for an animal that starts at the second peak, with reflecting ends of the domain. The numerical solution, on a spatial grid with spacing $\Delta y\ll h$, is given in Appendix~\ref{app:sim}.

\paragraph{Depletion by a group of foragers.}\label{sec:m-depl}\label{sec:m-depl-t}
We use the effective diffusion description of Eq.~\eqref{eq:effective} in the current resource $\phi(y,t)$, with the density of foragers $P(Y,t)$ in the mean-field equation
\begin{equation}
\partial_t\phi=-\gamma\,(\phi-\phi_0)-c\,\phi\,\big(G*P\big)
\label{eq:meanfield}
\end{equation}
with $\phi=\phi_0$ at $t=0$. At stationarity this gives $\phi=\phi_0/(1+g\,G*P)$ with $g=c/\gamma$, where $*$ is a convolution, and the use of space is the Boltzmann law of Eq.~\eqref{eq:boltzmann} in this resource, which we find self-consistently by damped iteration. The time course is obtained by solving Eqs.~\eqref{eq:effective} and \eqref{eq:meanfield} together, with the resources updated at every time step, and $\Omega(t)=\int_{Y_{\min}}^{Y_{\max}}\phi(Y,t)\,P(Y,t)\,dY$ is averaged in the same time bins as the simulation. In the simulations the food landscape is updated at each step from the density of foragers.

\paragraph{Two dimensions.}\label{sec:m-2d}
As in one dimension, the drift is $(h/\theta)\nabla\phi$, the diffusion coefficient per axis is $D_{\rm eff}=Dh^2/\theta^2$ and the selectivity is $\beta=\theta/(Dh)$ (derived in Appendix~\ref{app:diffusion}). The stationary use of space is the Boltzmann law $P\propto e^{\beta\phi}$ on the plane, and the time-dependent form is Eq.~\eqref{eq:effective} in two dimensions, solved numerically on a two-dimensional grid with the same scheme, from which we obtain $\Omega(t)=\sum_Y\phi(Y)\,P(Y,t\,|\,Y_0)$ for an animal that starts at the second peak on the diagonal. These approximations are tested against simulation.

\paragraph{Foraging success against the mobility.}
For the supplementary Fig.~\ref{fig:mobility}, which shows $\Omega$ against the mobility $\mu=h/\theta=\beta D_{\rm eff}$, the theory is the same as in Fig.~\ref{fig:effective}b,c for panel a (Boltzmann law and lattice diffusion in one dimension) and as in Fig.~\ref{fig:2d}c,d for panel b (in two dimensions).

\paragraph{Channel experiment.}
The quantities $\mathcal T$ and $\Pi_{\rm rich}$ of the channel experiment (Fig.~\ref{fig:corridor}) are first-passage properties of the diffusion with drift of Eq.~\eqref{eq:effective}. For a release at $Y_0$, with the richest site at $Y_{\rm rich}<Y_0$, the second richest site at $Y_{\rm sec}>Y_0$ and a reflecting end at $Y_{\rm end}$, the mean time is~\cite{Karlin1981,Gardiner2009,Redner2001}
\begin{equation}
\mathcal T=\int_{Y_{\rm rich}}^{Y_0}e^{-\beta\phi(z)}\int_{z}^{Y_{\rm end}}\frac{e^{\beta\phi(y)}}{D_{\rm eff}}\,dy\,dz
\label{eq:Tdiff}
\end{equation}
and the probability to reach the richest site first is
\begin{equation}
\Pi_{\rm rich}=\frac{\int_{Y_0}^{Y_{\rm sec}}e^{-\beta\phi(z)}\,dz}{\int_{Y_{\rm rich}}^{Y_{\rm sec}}e^{-\beta\phi(z)}\,dz}
\label{eq:Pdiff}
\end{equation}
The first exponential is the scale density, which weights each position by the barrier it presents (a low resource means a hard crossing) and sets the probability of reaching each end first. The second is the speed density, which weights it by the expected time spent there. Both quantities depend on the threshold through $\beta$ and, for the time, also through $D_{\rm eff}$. The lines of Fig.~\ref{fig:corridor} are Eqs.~\eqref{eq:Tdiff} and \eqref{eq:Pdiff}, which approximate for small $h$ and $\theta$ the exact discrete formulas of Appendix~\ref{app:corridor}.

\subsection{Numerical settings}\label{sec:m-num}
We simulated the model using the Euler-Maruyama scheme with a Brownian-bridge correction for the detection of exits~\cite{Bernal2016}, and compared every theoretical result with these simulations. Exits are detected when a step ends outside the window or, for steps that stay inside, with the Brownian-bridge crossing probability; in two dimensions the exit direction is the point where the straight segment joining the decision variable before and after the step crosses the circle. The ends of the landscape are reflecting. The settings of each figure are given in Appendix~\ref{app:sim}.

\section{Results}

\subsection{Decisions, residence time and use of space}

At a position $Y$ the animal accumulates evidence about the food landscape until it commits (Fig.~\ref{fig:intro}a). The decision is described by two numbers: the probability $\pi_+$ of stepping to larger $Y$ (Fig.~\ref{fig:decision}a) and the mean residence time $T$ (Fig.~\ref{fig:decision}b). At the resource peaks and at the valley floors the gradient vanishes, so the choice is a coin toss ($\pi_+=1/2$). The residence time is longest at the peaks, where the gradient across the window points back toward the center and holds the evidence near zero: the animal has nothing to follow, so it dithers. At the valley floors the gradient pushes the evidence outward and the decision is fast. On the slopes the choice is biased toward richer places and the animal decides quickly. A larger threshold makes the choice more reliable and the decision slower (a longer residence time $T$).

The decisions of successive cycles are independent given the position, so they define a chain on the positions, and its stationary distribution $P(Y)$ is shown in Fig.~\ref{fig:decision}c. When the threshold increases, the animal spends more of its time at the richest peak and the distribution concentrates there.

The foraging success $\Omega$ summarizes this use of space in one number. It increases with the valley-depth parameter $b$ for all thresholds. A foraging animal that spent equal time everywhere would not gain from $b$, since the peaks rise by as much as the valleys fall; the gain comes from spending more time on the peaks than in the valleys. Animals with a higher threshold, and hence a larger selectivity $\beta$, concentrate more on the highest peak and obtain a higher $\Omega$ (Fig.~\ref{fig:decision}d). The simulations agree with the theory in all panels of Fig.~\ref{fig:decision}.

A higher threshold has a price: the residence time at a resource peak is longer (Fig.~\ref{fig:decision}b), so the animal needs longer to leave a resource peak, including one that is not the richest, for a better one. This is at the origin of the trade-off at finite time that we describe below.

\subsection{Effective advection-diffusion description and foraging success}

For small thresholds and steps the animal behaves as a diffusion with drift, with drift $\nu_{\rm eff}(Y)=\mu\,\phi'(Y)$ and exploration diffusivity $D_{\rm eff}=Dh^2/\theta^2$. The ratio of the mobility to the diffusivity is $\mu/D_{\rm eff}=\beta=\theta/(Dh)$, which we call the selectivity: the stationary distribution of this diffusion is the Boltzmann law $P\propto\exp[\beta\phi]$. The exponential form is the one used for resource selection functions~\cite{Manly2002,Fortin2005,Avgar2016}, so that $\beta$ gives the selection coefficient a cognitive interpretation (see Discussion). The selectivity and the exploration diffusivity are both set by the threshold: a more selective animal is also a slower explorer. In the limit $\beta\to\infty$ at small $\theta$ (low noise or small steps), the Boltzmann law becomes a delta function at the global maximum of $\phi$, so that $\Omega\to\phi_{\max}$. However, the time needed to cross from one peak to a better one grows as $e^{\beta\Delta\phi}$, where $\Delta\phi$ is the barrier height between them, measured from the lower peak, so a highly selective animal may take an exponentially long time to reach the best peak.

\begin{figure*}[t]
\centering
\includegraphics[width=0.9\textwidth]{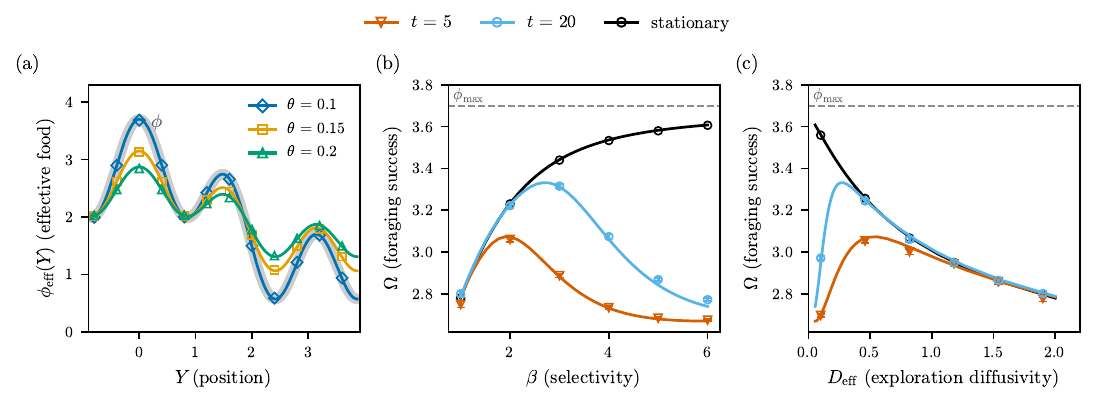}
\caption{\textbf{Effective advection-diffusion description and foraging success.} (a) Effective food landscape for three thresholds $\theta$, compared with the food landscape $\phi$ (grey). (b,c) Foraging success $\Omega$ as a function of (b) the selectivity $\beta$ and (c) the exploration diffusivity $D_{\rm eff}$ ($\theta$ scanned); the mobility is shown in Fig.~\ref{fig:mobility}. Black: stationary value. Colors: value at two times for an animal that starts at the second peak. Lines correspond to the theory and markers to numerical simulations. Error bars are standard errors and are smaller than the markers in most cases.}
\label{fig:effective}
\end{figure*}

In simulations we measured the drift of the animal at each position from the displacement and duration of single cycles. Integrating it gives an effective food landscape (Fig.~\ref{fig:effective}a). It has the shape of $\phi$, with the same peaks and valleys, but the deviations from its constant are multiplied by the mobility $\mu=h/\theta$: it coincides with $\phi$ when $\mu=1$ and is flatter when $\mu<1$.

We then computed the foraging success as a function of the selectivity $\beta$ (Fig.~\ref{fig:effective}b) and of the exploration diffusivity $D_{\rm eff}$ (Fig.~\ref{fig:effective}c). At fixed $D$ and $h$, both axes are set by the threshold, so the two panels show the same one-parameter family along different axes; the foraging success as a function of the mobility $\mu$ is in the supplementary Fig.~\ref{fig:mobility}a, where it shows a trend similar to that against $D_{\rm eff}$, since both decrease when the threshold increases. At stationarity (Boltzmann law) the foraging success increases with the selectivity and approaches, but stays below, the maximum of the resource. At finite time, for an animal that starts at the second peak, the success depends on the time available. For low selectivity the animal relaxes quickly and $\Omega(t)$ barely depends on $t$. For high selectivity $\Omega(t)$ stays below the stationary value, because the animal has not yet left the second peak. Each time budget has a best selectivity, which is larger for longer budgets. For a short budget the animal does best by moving almost at random, and for the long budget it does best by being selective. This is an exploration-exploitation trade-off: how much evidence an animal should demand depends on how long it expects to forage. The simulations agree with the diffusion description in all panels of Fig.~\ref{fig:effective}.

\subsection{Resource depletion by a foraging group}

\begin{figure*}[t]
\centering
\includegraphics[width=0.9\textwidth]{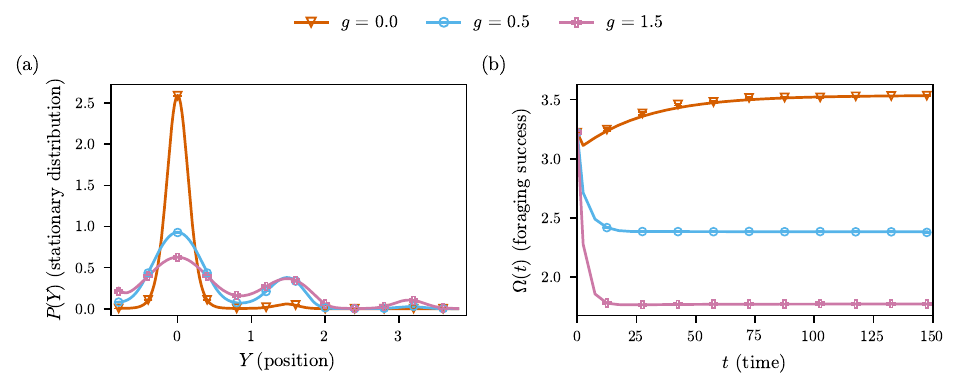}
\caption{\textbf{Many foragers sharing a depleting resource.} (a) Stationary distribution $P(Y)$ of the position for three depletion strengths $g$ ($g=0$ is the fixed landscape). (b) Foraging success $\Omega(t)$ as a function of time for the same $g$. The threshold is $\theta=0.2$ in both panels, and the recovery rate $\gamma$, the range $\ell$ of the depletion kernel and the other parameters are given in Appendix~\ref{app:sim}. Lines correspond to the theory and markers to numerical simulations. Error bars are standard errors and are smaller than the markers in most cases.}
\label{fig:depletion}
\end{figure*}

So far the landscape $\phi(y)$ was static, unchanged by foraging. We now let the animals consume the resource. Many foragers share one landscape, each consumes the resource around its position, and the resource recovers toward its original value. Their common density $P$ then determines the resource that all of them see. Depletion lowers the resource where the animals are most numerous and pushes them toward the poorer peaks: as the depletion strength $g$ increases, the stationary distribution moves weight from the richest peak to the other peaks (Fig.~\ref{fig:depletion}a). The foraging success $\Omega(t)$ starts from the undepleted resource, with half of the foragers at each of the two richest peaks (Fig.~\ref{fig:depletion}b). With depletion, $\Omega(t)$ first falls as the resource is consumed and then levels off at a stationary value that is lower for stronger depletion. Without depletion ($g=0$), it first dips slightly and then rises slowly, as the foragers that start at the second peak move to the richest one. The self-consistent theory reproduces the stationary distributions, and the mean-field theory reproduces the time course of $\Omega(t)$. At stationarity the use of space depends on the recovery rate $\gamma$ only through the depletion strength $g=c/\gamma$; $\gamma$ itself sets the time scale on which the resource, and therefore $\Omega(t)$, reaches this state. How the best selectivity depends on how fast the resource grows back should be checked.

\subsection{Extension to two dimensions}

\begin{figure*}
\centering
\includegraphics[width=0.9\textwidth]{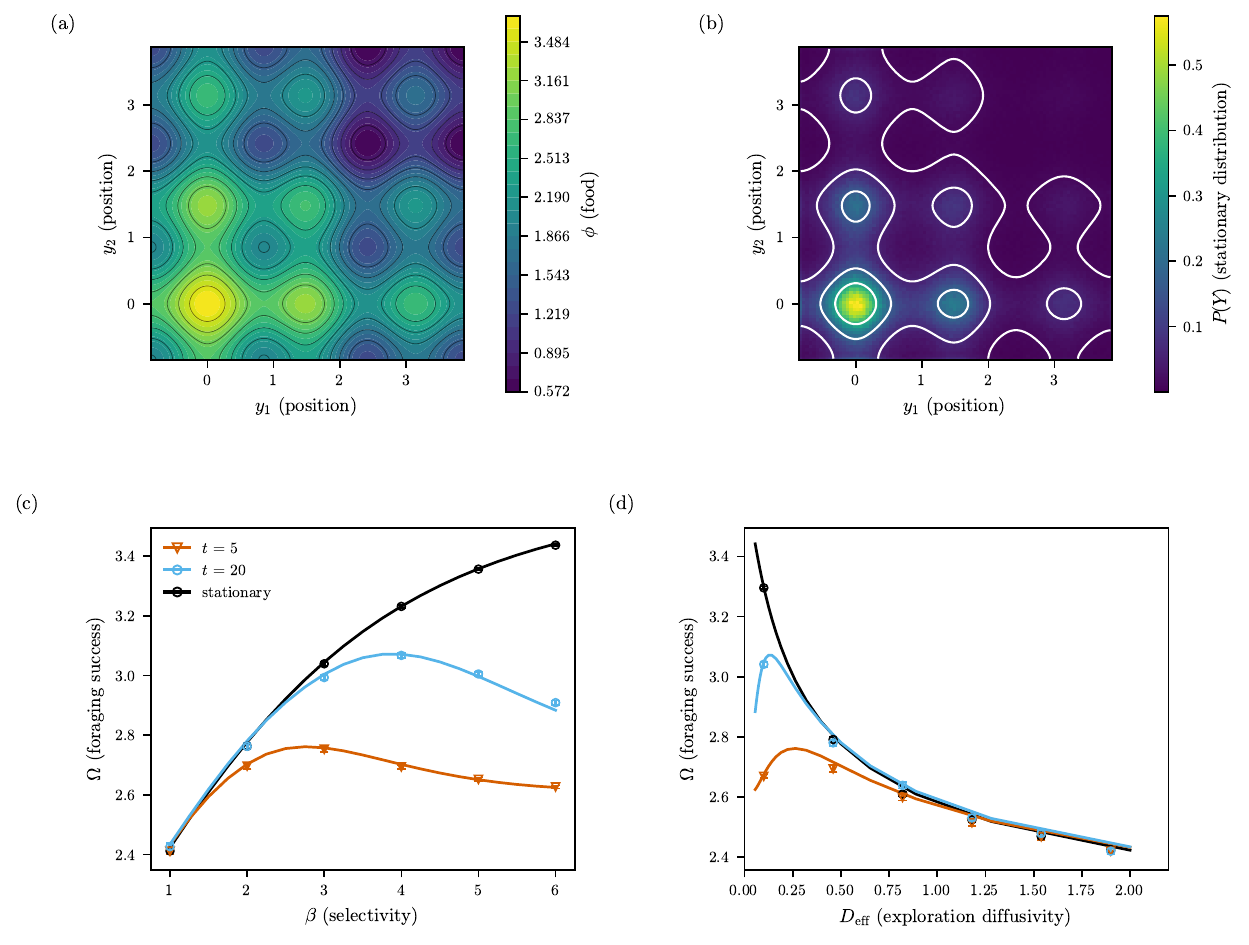}
\caption{\textbf{Two-dimensional landscape.} (a) Food landscape $\phi(y_1,y_2)$. (b) Use of space: simulated stationary distribution $P(Y)$ (color) and theoretical contours (white lines). (c,d) Foraging success $\Omega$ as a function of (c) the selectivity $\beta$ and (d) the exploration diffusivity $D_{\rm eff}$ ($\theta$ scanned); the mobility is shown in Fig.~\ref{fig:mobility}b. Black: stationary value. Colors: value at two times for an animal that starts at the second peak on the diagonal. Lines correspond to the theory and markers to numerical simulations. Error bars are standard errors and are smaller than the markers in most cases.}
\label{fig:2d}
\end{figure*}

In two dimensions the decision variable moves in a disk and the animal steps in the direction of the exit point. The landscape has several resource peaks (Fig.~\ref{fig:2d}a). The use of space follows $P\propto\exp[\beta\phi]$ (Fig.~\ref{fig:2d}b). The foraging success follows the same trends as in one dimension (Fig.~\ref{fig:2d}c,d). At stationarity it increases with the selectivity. For an animal that starts at the second peak on the diagonal, the success at finite time is highest at an intermediate selectivity, and this best selectivity is larger at the longer time. The trade-off between choosing well and moving on therefore remains in two dimensions. The foraging success as a function of the mobility is in the supplementary Fig.~\ref{fig:mobility}b, with a trend similar to that against $D_{\rm eff}$ (Fig.~\ref{fig:2d}d). The simulations agree with the theory in all panels of Fig.~\ref{fig:2d}.

\subsection{An experimental example: a channel with odor sources}

\begin{figure*}[t!]
\centering
\includegraphics[width=0.8\textwidth]{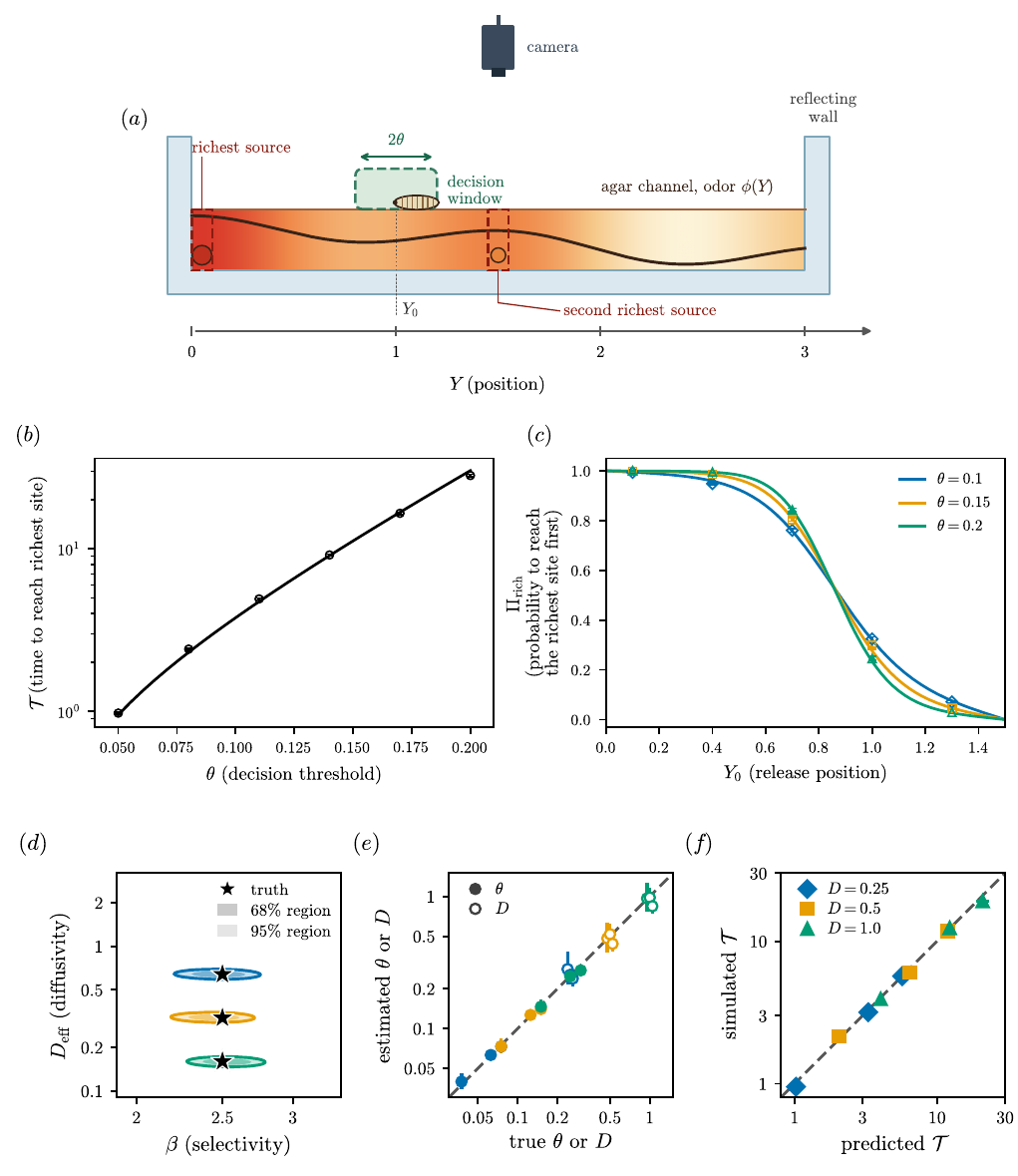}
\caption{\textbf{An experimental example: a channel with odor sources.} (a) Schematic of the set-up (not to scale): a larva released at $Y_0$ in an agar channel with odor sources, so that the attractiveness of the odor follows $\phi(Y)$. The decision window of width $2\theta$ is centered on the head. The trial ends when the larva reaches the richest source, and in (c) also the second richest; the far wall is reflecting. (b) Mean time $\mathcal T$ to reach the richest site from the second richest site, against the threshold $\theta$. (c) Probability $\Pi_{\rm rich}$ to reach the richest site before the second richest, against the release position $Y_0$, for three thresholds $\theta$ ($\Pi_{\rm rich}=1$ at the richest site and $0$ at the second richest). Lines correspond to the theory and markers to numerical simulations. Error bars are standard errors and are smaller than the markers in most cases. (d,e,f) Recovery of the parameters of the animal from simulated tracks (Appendix~\ref{app:bayes}). (d) Posterior of the selectivity $\beta$ and the exploration diffusivity $D_{\rm eff}$ for three animals with the same $\beta=2.5$ and different noise $D$ (68\% and 95\% regions; stars: true values). (e) Posterior median and 95\% credible interval of $\theta$ (filled) and $D$ (open) against their true values for nine animals (dashed line: exact recovery). (f) Mean time $\mathcal T$ to reach the richest site in the channel, predicted from the arena posterior against simulated (dashed line: equality). Colors give the true $D$.}
\label{fig:corridor}
\end{figure*}

We suggest a possible way to test the model and to identify the decision strategy an animal uses from its movement, in a one-dimensional set-up (Fig.~\ref{fig:corridor}a). A \emph{Drosophila} larva is released at a chosen position $Y_0$ in an agar channel with odor sources of different strengths placed along it, which give the landscape of Eq.~\eqref{eq:landscape}. The strongest source is the richest site and a weaker one is the second richest site. An overhead camera tracks the head of the larva, and the trial ends when it reaches a source. We ask two questions that tracking can answer: how long does the animal take to reach the richest site, and which of the two sites does it reach first?

An animal released at the second richest site has to cross the valley to reach the richest site. The mean time to do so grows quickly with the threshold (Fig.~\ref{fig:corridor}b). A more selective animal chooses more reliably, but it leaves the second richest site more slowly. This is the trade-off of Fig.~\ref{fig:effective} measured on a single passage. The simulations agree with the theory, except for the time at the largest threshold, where the diffusion theory is slightly above the simulations; the exact chain of Appendix~\ref{app:corridor} agrees with them.

Which site is reached first depends mainly on the release position (Fig.~\ref{fig:corridor}c). Animals released close to the richest site reach it, and animals released close to the second richest site reach that one. The switch occurs near the valley floor between the two sites, and the threshold changes it only slightly: a higher threshold makes the switch a little sharper. The two readouts are not equally informative about the threshold. The probability $\Pi_{\rm rich}$ changes little with $\theta$ (Fig.~\ref{fig:corridor}c), so it hardly separates the thresholds. The time $\mathcal T$ changes by more than an order of magnitude over the thresholds shown (Fig.~\ref{fig:corridor}b). The reason is that $\Pi_{\rm rich}$ depends on the threshold only through the selectivity $\beta$, whereas $\mathcal T$ depends on both $\beta$ and the exploration diffusivity $D_{\rm eff}$. A measure of $\mathcal T$ therefore gives $D_{\rm eff}$, and the selectivity $\beta$ can be read from the distribution of positions (Fig.~\ref{fig:decision}c). Together they identify the parameters of the animal: since $\beta^2D_{\rm eff}=1/D$ the noise of the evidence is $D=1/(\beta^2D_{\rm eff})$, and since $\mu=\beta D_{\rm eff}=h/\theta$ the threshold is $\theta=h/(\beta D_{\rm eff})$, once the step length $h$ is read from the tracks. We tested this by Bayesian inference on idealized simulated tracks, in which each decision is recorded as a position, a direction and a duration (Fig.~\ref{fig:corridor}d,e). Tracks from a closed arena recover $\theta$ and $D$, and the posterior predicts the mean time in the channel (Fig.~\ref{fig:corridor}f). The identification assumes that the landscape is known and that the gradient enters the evidence with unit gain.

\section{Discussion}

We have developed a mechanistic theory of foraging in a continuous landscape. An animal accumulates noisy evidence about the local gradient of the resource, steps when the evidence reaches a threshold, and starts again. The theory rests on two assumptions: that perceptual decision-making underlies the decision, and that the animal moves in a stop-and-go manner, so that each decision cycle is one physical step. Under these assumptions the threshold, the noise of the evidence and the step determine how the animal uses space. We found five main results. First, the animal uses the landscape according to a Boltzmann law of the resource, with a selectivity that combines the threshold, the noise and the step. Second, for small steps the process reduces to an effective advection-diffusion, whose exploration diffusivity is linked to the selectivity; the exact chain of decisions gives the distribution otherwise. Third, selectivity trades off with mobility: a more selective animal concentrates on the richest places but takes longer to leave a good place for a better one, so the best selectivity depends on the time available. Fourth, these results extend to resources depleted by a group of foragers and to two dimensions. Fifth, in the channel experiment the threshold and the noise of the evidence can be identified from tracks of behavior. Below we discuss what selectivity means for habitat selection, how the effective description compares with chemotaxis and with patch foraging, how the interaction with the landscape changes the use of space, how the model can be tested, and what its limits are.

\subsection{Comparison with resource selection functions}

Resource selection functions give the relative probability that an animal uses a location as an exponential function of the habitat found there~\cite{Manly2002,Fieberg2021}. Our model gives the same form when the steps and thresholds are small compared with the variation of the landscape: the animal uses space according to a Boltzmann law of the resources, with coefficient $\beta=\theta/(Dh)$. The coefficient, which is fitted to data in resource selection analyses, has here a mechanistic meaning. It is the evidence the animal requires, relative to the noise and to its step.

Step selection functions combine a movement kernel, which describes how the animal moves regardless of the habitat, with a resource selection function at the end of the step~\cite{Fortin2005,Avgar2016}. The two are usually fitted separately to tracking data~\cite{Potts2023,Signer2024,Rogers2025}. In our model they are not independent. The ratio $\mu/D_{\rm eff}=\beta$ is the analog of the Einstein-Smoluchowski relation, which links the mobility of a particle to its diffusivity through the temperature, with $\beta$ playing the role of an inverse temperature (this is an analogy: the animal has no temperature, and $\beta=\theta/(Dh)$ is set by the decision process): the movement sets how fast the stationary distribution is reached, and the selectivity sets the distribution itself. Two animals with the same selectivity and different mobilities use space in the same way, but relax to it at different speeds.

Resource selection functions describe the stationary use of space. The model also gives the approach to it. A more selective animal explores less, so its success at finite time depends on where it starts and on the time available. With a short time budget the best strategy is to move almost at random, because a selective animal has not left its starting peak. With a long budget the best strategy is to be selective, because the animal has time to cross the valley and then stays at the richest peak. The best selectivity therefore increases with the time available, as for the decision boundaries that collapse as a deadline approaches and are optimal under some conditions in decision theory~\cite{Malhotra2018}.

\subsection{Comparison with chemotaxis}

Our effective description has the form used for chemotaxis. A population of walkers in a gradient is described by the flux $J=-D_{\rm eff}\,\partial_Y P+\mu\,P\,\partial_Y\phi$ (Keller-Segel form)~\cite{KellerSegel1971,BergPurcell1977}, with a random motility $D_{\rm eff}$ and a chemotactic sensitivity $\mu$, the mean drift per unit gradient. The same two quantities are used for bacterial run-and-tumble chemotaxis~\cite{Chatterjee2011,GomezNava2018}. In our model $D_{\rm eff}=Dh^2/\theta^2$ and $\mu=\beta D_{\rm eff}=h/\theta$. The cycle of the model also resembles run-and-tumble motion~\cite{Berg1972}, or an equivalent stop-and-go movement: the animal stops, senses its surroundings until the evidence reaches the threshold, and then chooses a direction and moves.

The model differs from chemotaxis on one point: the drift is not given by a receptor response but follows from the decision. In chemotaxis the random motility and the chemotactic sensitivity are generally independent, whereas here $\theta$ sets both, so changing it changes mobility and selectivity together. This produces the trade-off between finding the best place quickly and staying there. Animals searching for food often switch between an intensive search in a small area and an extensive search over a larger one~\cite{Calhoun2014}. The model has both without a switching rule: far from the resource peaks the gradient is small and the animal diffuses with $D_{\rm eff}$, and close to a peak the drift dominates and the animal stays.

\subsection{Comparison with patch foraging}

Our model differs from patch theory in what sets the time to leave a peak. The marginal value theorem compares the intake rate at a patch with the average rate of the environment~\cite{Charnov1976,StephensKrebs1986}, so the level of the resource decides. Here the animal responds only to the gradient, so adding a constant to the landscape changes nothing, and the time to leave a peak is set by the shape of the landscape around it: it grows as $e^{\beta\Delta\phi}$ with the depth $\Delta\phi$ of the surrounding valley~\cite{Gardiner2009}, with a prefactor that depends on the curvatures at the peak and at the valley floor. Two peaks of equal height can therefore have very different residence times, and a lower peak with a shallow valley can be left sooner than a higher one with a deep valley, which tracking data can test by varying the valley depth. Deviations of foragers from the marginal value theorem have been explained by uncertainty in the decision process~\cite{Kilpatrick2021}, and a comparison with patch foraging that includes depletion is a direction for future work.

\subsection{Interaction with the landscape}

Foragers also change the landscape they follow. With shared depletion, the food landscape that an animal sees depends on where the others have been, and the use of space becomes the solution of a self-consistent problem instead of a fixed Boltzmann law. In the model this pushes the group toward the poorer peaks as the richest one is exhausted, and it lowers the foraging success of the group by an amount that the mean-field theory predicts. Feedbacks between consumers and resources are central in theoretical ecology~\cite{abrahmsEmergingPerspectivesResource2021,muellerSearchNavigationDynamic2008}. Grazing is a natural case: grazers remove the biomass that attracts them, the vegetation recovers at its own rate, and patterns of use appear that are neither uniform nor random. The ratio $g=c/\gamma$ of consumption to recovery sets the strength of the feedback. Comparing the recovery time $1/\gamma$ with the residence time at a peak would show whether animals deplete a peak before leaving it. A single forager that depletes its own resources would respond to its own history and be pushed away from its track. We did not treat this case, because the food landscape then depends on the path of one forager, which the mean-field theory does not describe.

\subsection{Testing the model}

The model gives quantities that can be measured on real animals: the distribution of positions, from which $\beta$ follows, the time spent at peaks of different depths, from which $D_{\rm eff}$ follows, and the dependence of both on the time available to the animal. Together $\beta$ and $D_{\rm eff}$ identify the evidence noise, $D=1/(\beta^2D_{\rm eff})$, and, given the step length $h$ read from the tracks, the threshold, $\theta=h/(\beta D_{\rm eff})$, as we verified on simulated tracks (Fig.~\ref{fig:corridor}d,e,f). Both $\beta$ and $D_{\rm eff}$ can in principle be obtained from motion tracking: the distribution of positions and the times to reach a source need only the tracked position of the animal over time and the measured odor profile, while inference at the level of single decisions needs the track to be segmented into steps, each with a position, a direction and a duration. Tracking data make such tests possible~\cite{Kays2015,Strandburg2015,Nathan2022}. The channel experiment of Fig.~\ref{fig:corridor} is one realization. The animal is released at a chosen distance from the odor sources, and the time to reach the richest site and the site reached first are recorded. For \emph{Drosophila} larvae the set-up is the continuous counterpart of a patch-foraging experiment~\cite{Mudunuri2026}, with a single odor gradient in place of separate patches. Varying the strength of a source, the distance between the sites and the distance to the release point would test the model further, since the time spent at a peak should grow as $e^{\beta\Delta\phi}$ with the depth of the valley. The time to reach the richest site is the more sensitive readout of the threshold, whereas the choice between sites depends on it only through $\beta$ and changes slowly. These measurements would characterize species by their trade-off between exploring and exploiting, and would help to explain distributions of animals that are neither uniform nor random~\cite{FretwellLucas1970,Borger2008}.

% \subsection{Other possible interpretation of the model}

% In all the analyses above the landscape acts on where the animal stays and for how long. The model can also be read in another way, in which the sensory range of the animal (its evidence $x$) and its physical position $Y$ form one entity, $Y+x$. In two dimensions the animal is then a ball of radius $\theta$ centered on its position, which can be seen as its scope. The metrics of the paper are first-passage properties of this ball: the animal moves when the evidence reaches the boundary of its scope, and in the corridor experiment the absorbing and reflecting conditions apply to the boundary of the scope, not to a point. This is why the position in Fig.~\ref{fig:corridor}a is the head and the window is centered on it.

% The size of the scope could itself be learned. A large scope would bring the animal to the best site if the environment is familiar, as in a L\'evy flight, and a small one would suit an environment that changes. The model could also serve as the decision rule of mechanistic agent-based models of foragers under resource constraints~\cite{Kim2025MetabolicABM}, which could include social rules~\cite{BlumMoyse2025b}.

\subsection{Limits and future directions}

The main limit is the small-step reduction. For thresholds and steps that are small compared with the width of the resource peaks (in our simulations $h=0.1$ and $\theta$ is at most about $0.3$, against a valley-to-peak distance of order $0.8$), a diffusion with drift $(h/\theta)\nabla\phi$ describes the position, and selectivity and exploration speed depend on the same ratio. Outside this regime, for example when the step is comparable to the width of a peak, the exact chain of cycles remains valid. We used it for the decision quantities of Fig.~\ref{fig:decision}.

In the model the window is centered on the position $Y$ of the animal and is symmetric. For a larva $Y$ is the head, which samples the odor~\cite{Davies2015}, and not the center of the body, which lags behind by about half a body length. A window that is wider in the direction of motion, or that follows the sweeping of the head, would be a more realistic description of the sensing range. We also assumed that the animal senses the gradient exactly where it stands, with noise. A detection function would make the perceived landscape the convolution of the food landscape with that function. The evidence would then be the gradient of the convolved landscape, and its range would add a length scale, as in models of perceptual range~\cite{faganPerceptualRangesInformation2017}. Evidence about the absolute level of resources, or about its change in time, would change the drift and leave the structure of the framework unchanged. Identifying $\theta$ and $D$ from tracks assumes that this perceived landscape is known and that the gradient enters the evidence with unit gain; with an unknown gain only combinations of $\theta$, $D$ and the gain are identifiable.

In the model the threshold, and therefore the selectivity, is fixed in time. A selective animal that starts at a poor peak can stay there for an exponentially long time (Fig.~\ref{fig:corridor}b). An animal that adapts its boundaries to the landscape would not stay stuck. It could lower its threshold when the resource that it finds stays low, to explore, and raise it again at a rich place, to stay. This is the idea of the time-dependent decision boundaries of decision theory~\cite{Malhotra2018}, driven here by the landscape and not only by time. It would also link the model to search theory, in which an animal alternates between exploring and exploiting~\cite{Benichou2011,Vergassola2007,Barbieri2011}. The model could address it by letting the threshold depend on the resource recently encountered or on the time spent at the same place. The size of the sensory range, which is set by the threshold $\theta$, could itself be learned. A large range would bring the animal to the best site if the environment is familiar, as in a L\'evy flight~\cite{Viswanathan1999}, and a small one would suit an environment that changes.

The model has no memory. After each step the evidence is reset to zero, so successive decisions are independent given the position, and this is what makes the position a simple chain. A forager with memory would reset the evidence to a value biased by its past experience, as in models of patch foraging with learning~\cite{BlumMoyse2025c}. A bias toward the direction of the last step would create persistence in the movement, and a bias toward a place that was rich in the past would bring the animal back to it. Such a bias shifts the starting point of the evidence inside the window, so it changes both the choice of direction and the time of the decision. It also breaks the independence of successive decisions, so the exact chain would no longer apply.

Our landscapes are static or depleted by the foragers. Landscapes that are unpredictable in space and time are expected to favor nomadism~\cite{muellerSearchNavigationDynamic2008}, and the model could address this by letting the landscape move. In the context of grazing, the model could be used to ask how human activity, fire or disease change the vegetation and, through it, the foraging of grazers~\cite{Pichon2025}.

The model could also serve as the decision rule of mechanistic agent-based models of foragers under resource constraints~\cite{Kim2025MetabolicABM}. The social versions of evidence-accumulation foraging~\cite{Bidari2022,BlumMoyse2025a,BlumMoyse2025b} suggest an extension in which foragers influence each other's evidence, which would couple their selectivities and their use of space. The shared depletion considered here is a first step in this direction.

\section*{Acknowledgments}
 All authors acknowledge support from the Deutsche Forschungsgemeinschaft (DFG, German Research Foundation) under Germany’s Excellence Strategy, EXC 2117-422037984. A.E.H. and A.S. are supported by the Human Frontier Science Program (RGP006/2025).

\section*{Code availability}
The Python scripts that generate every figure are provided with the paper (theory and simulations).

\appendix

\section{Derivation of the diffusion description}\label{app:diffusion}
We derive the effective description of the position from the decision process. It holds when the threshold $\theta$ is small, so that the gradient is nearly constant across the decision window, and when the step $h$ is small, so that the position changes slowly compared with the scale of the landscape.

\emph{Decision cycle for a constant slope.} At position $Y$ we replace the gradient in the window by its value at the centre, $\phi'(Y)$ (this uses that $\theta$ is small). The evidence is then a drift-diffusion process with constant drift $\phi'$ and the classical results~\cite{Bogacz2006} apply,
\begin{equation}
\begin{gathered}
\pi_+=\frac{1}{1+e^{-\theta\phi'/D}}\qquad \pi_-=1-\pi_+\\
\pi_+-\pi_-=\tanh a\qquad a=\frac{\theta\phi'}{2D}\\
T=\frac{\theta}{\phi'}\tanh a=\frac{\theta^2}{2D}\,\frac{\tanh a}{a}
\end{gathered}
\label{eq:ddm}
\end{equation}
so that $\pi_\pm$ and $T$ depend on $Y$ only through the local slope $\phi'(Y)$.

\emph{Drift and diffusion coefficient.} Over many cycles the displacement $\Delta Y=\pm h$ and the duration $T$ of a cycle form a renewal-reward process~\cite{Cox1962,Ross1996}, which is the mapping of a continuous diffusion onto a discrete cumulative process used in Ref.~\cite{Lindner2001}. Its long-time drift and diffusion coefficient are
\begin{equation}
\begin{gathered}
\nu_{\rm eff}=\frac{\langle \Delta Y\rangle}{\langle T\rangle}=\frac{h(\pi_+-\pi_-)}{T}\\
D_{\rm eff}=\frac{\mathrm{Var}(\Delta Y)-2\nu_{\rm eff}\,\mathrm{Cov}(\Delta Y,T)+\nu_{\rm eff}^2\,\mathrm{Var}(T)}{2\,\langle T\rangle}
\end{gathered}
\label{eq:renewal}
\end{equation}
Inserting Eq.~\eqref{eq:ddm} in the first line of Eq.~\eqref{eq:renewal}, the drift is
\begin{equation}
\nu_{\rm eff}(Y)=\mu\,\phi'(Y)\qquad \mu=\frac{h}{\theta}
\end{equation}
For the diffusion coefficient we need three more ingredients. The variance of the displacement is $\mathrm{Var}(\Delta Y)=h^2(1-\tanh^2a)$. For a constant drift the duration of the cycle has the same law whichever boundary is reached~\cite{Bogacz2006}, so $\mathrm{Cov}(\Delta Y,T)=0$. The variance of the duration is~\cite{Srivastava2016} $\mathrm{Var}(T)=\theta^4\big(\tanh a-a\,\mathrm{sech}^2a\big)/(4D^2a^3)$. Inserting these in Eq.~\eqref{eq:renewal} gives
\begin{equation}
D_{\rm eff}=\frac{Dh^2}{\theta^2}
\end{equation}
for every slope. The variance of the duration compensates the dependence of the variance of the displacement on the slope, so the diffusion coefficient of the position is uniform.

\emph{Fokker-Planck equation and Boltzmann law.} For small steps the position is a diffusion with the drift $\nu_{\rm eff}(Y)$ and the diffusion coefficient $D_{\rm eff}$ (this uses that $h$ is small), so that its density obeys the Fokker-Planck equation Eq.~\eqref{eq:effective}. At stationarity the flux vanishes, $\nu_{\rm eff}(Y)\,P-D_{\rm eff}\,\partial_YP=0$, that is
\begin{equation}
\partial_Y\ln P=\frac{\nu_{\rm eff}(Y)}{D_{\rm eff}}=\beta\,\phi'(Y)
\end{equation}
with $\beta=\mu/D_{\rm eff}=\theta/(Dh)$, which gives the Boltzmann law of Eq.~\eqref{eq:boltzmann}, $P(Y)\propto e^{\beta\phi(Y)}$.

\emph{Two dimensions.} The same steps as in one dimension, with the mean exit time $\theta^2/(4D)$ of a free diffusion in the disk, give the drift $(h/\theta)\nabla\phi$ and the diffusion coefficient per axis $D_{\rm eff}=Dh^2/\theta^2$. The selectivity is therefore the ratio of the drift gain to the diffusivity, $\beta=(h/\theta)/D_{\rm eff}=\theta/(Dh)$, exactly as in one dimension.

\section{Exact first passage in the channel}\label{app:corridor}
We derive $\mathcal T$ and $\Pi_{\rm rich}$ without the small-step approximation. Eqs.~\eqref{eq:Tdiff} and \eqref{eq:Pdiff} are their diffusion limit. The animal follows the chain of decisions of Eq.~\eqref{eq:psi} on the sites $Y_k=kh$~\cite{Karlin1981}, where $k=0$ is the richest site, $k=K$ the second richest site ($Y_{\rm sec}=Kh$) and $k=n$ the reflecting end ($Y_{\rm end}=nh$). At the end an outward step leaves the animal on the end site.

\emph{Mean time to the richest site.} Let $\tau_k$ be the mean time to go from the site $k$ to the site $k-1$. A cycle at $k$ lasts $T(Y_k)$ and then either reaches $k-1$ or moves up, so that $\pi_-(Y_k)\,\tau_k=T(Y_k)+\pi_+(Y_k)\,\tau_{k+1}$. Multiplying by $\psi(Y_k)$ and using detailed balance, $\psi(Y_k)\,\pi_-(Y_k)=\psi(Y_{k-1})\,\pi_+(Y_{k-1})$, the terms telescope, as in the mean first-passage times of birth-death chains~\cite{Karlin1981,Redner2001}, and the mean time to reach the richest site from the site $k_0$ is
\begin{equation}
\mathcal T(k_0)=\sum_{k=1}^{k_0}\tau_k\qquad \tau_k=\frac{\sum_{i\ge k}\psi(Y_i)\,T(Y_i)}{\psi(Y_k)\,\pi_-(Y_k)}
\label{eq:Tfp}
\end{equation}

\emph{Probability to reach the richest site first.} From the site $j$ with $0\le j\le K$, the probability that the animal is absorbed at the richest site and not at the second richest site is~\cite{Karlin1981,Redner2001,Gardiner2009}
\begin{equation}
\Pi_{\rm rich}(j)=\frac{\sum_{i=j}^{K-1}r_i}{\sum_{i=0}^{K-1}r_i}\qquad r_i=\prod_{k=1}^{i}\frac{\pi_-(Y_k)}{\pi_+(Y_k)}\quad r_0=1
\label{eq:Pfp}
\end{equation}
In the diffusion limit these sums become the integrals of Eqs.~\eqref{eq:Tdiff} and \eqref{eq:Pdiff}.

\section{Simulation settings per figure}\label{app:sim}
The parameters are $D=0.5$ for the diffusion coefficient of the evidence, $h=0.1$ for the step, and $b=0.7$ for the depth of the valleys unless stated otherwise. The time step is $\Delta t=\min\big(5\times10^{-3},\ \tau_{\rm free}/20\big)$ in one dimension, $\min\big(4\times10^{-3},\ \tau_{\rm free}/20\big)$ in two and $\min\big(2\times10^{-3},\ \tau_{\rm free}/30\big)$ for single decisions, where $\tau_{\rm free}$ is the mean time that a free diffusion takes to leave the window, $\theta^2/(2D)$ in one dimension and $\theta^2/(4D)$ in the disk of two dimensions; a decision therefore lasts many time steps and the exit is resolved whatever the threshold. In the stationary simulations, half of the foragers start at the richest peak, $Y=0$ (or $Y=(0,0)$ in two dimensions), and half at the second peak, $Y=1.5$ (or $Y=(1.5,1.5)$, on the diagonal); the stationary run lasts $t=\max(300,\,37500\,\theta^2)$ in one dimension and $t=\max(60,\,7500\,\theta^2)$ in two, and the first third is discarded. The finite-time runs last $t=20$ and start at the second peak, $Y_0=1.5$ in one dimension and $Y_0=(1.5,1.5)$ in two dimensions. Single decisions run until the decision variable leaves the window, and the channel runs last until the forager is absorbed, for at most $t=2000$. Standard errors of the stationary distributions are computed from 20 blocks of foragers.
 
The lattice has $47$ sites in one dimension, from $Y=-0.8$ to $3.8$, with reflecting ends at the outer valley floors. In two dimensions it has $47\times47$ sites, and the simulated position is reflected at the edges of the square between $-0.85$ and $3.87$ on each axis, the outer valley floors.
 
\begin{itemize}\setlength{\itemsep}{0pt}
\item Fig.~\ref{fig:intro}a: one simulated cycle started at $Y=0.62$ with $\theta=0.2$.
\item Fig.~\ref{fig:decision}a,b: $4\times10^5$ cycles, each started at one of 12 evenly spaced positions from $Y=-0.8$ to $3.6$ (spacing $0.4$), for $\theta=0.1,0.15,0.2$.
\item Fig.~\ref{fig:decision}c: $10^3$ foragers, with the stationary distribution recorded at the same 12 lattice sites as panels a,b; for $\theta=0.15$ and 0.2 the stationary run is three times longer than the duration given above.
\item Fig.~\ref{fig:decision}d: $10^3$ foragers for $b=0.3$, 0.5, 0.7, 0.9 and 1.1; for $\theta=0.15$ and 0.2 the stationary run is three times longer than the duration given above.
\item Fig.~\ref{fig:effective}b,c: stationary values from $10^3$ foragers; finite-time values from $3\times10^3$ foragers all started at $Y_0=1.5$ (values at $t=5$ and 20). The six values of each of $\beta$, $\mu$ and $D_{\rm eff}$ are evenly spaced over the plotted range ($\beta=1$ to 6, $\mu=0.35$ to 2, $D_{\rm eff}=0.1$ to 1.9); the mobility $\mu$ is shown in Fig.~\ref{fig:mobility}.
\item Fig.~\ref{fig:effective}a: $4\times10^5$ single cycles, started at each of 31 positions between the outer valley floors, with the measured drift integrated by a cubic spline and evaluated at the 12 positions of Fig.~\ref{fig:decision}a,b.
\item Fig.~\ref{fig:depletion}: $10^3$ foragers on a shared grid of the food landscape with spacing 0.02, run for $t=1500$ with the first 500 discarded, with $\gamma=0.2$ and $\ell=0.1$; $P(Y)$ averaged over the last interval of length 1000 and $\Omega(t)$ averaged in bins of width 5.
\item Fig.~\ref{fig:2d}b,c,d and Fig.~\ref{fig:mobility}b: stationary values from $10^3$ foragers (the map is for $\theta=0.1$); finite-time values from $3\times10^3$ foragers all started at $Y_0=(1.5,1.5)$ (values at $t=5$ and 20). The six values of $\beta$, $\mu$ and $D_{\rm eff}$ are the same as for Fig.~\ref{fig:effective} and Fig.~\ref{fig:mobility}, evenly spaced in each panel, and each is simulated for the stationary value and for the two times.
\item Fig.~\ref{fig:corridor}a is a sketch. Mapping the units to a larva (body length, channel length, step) requires a calibration that is not done here.
\item Fig.~\ref{fig:corridor}b: $4\times10^3$ foragers released at $Y_0=1.5$ for each of six evenly spaced thresholds from $\theta=0.05$ to $0.2$, absorbed at $Y=0$ and reflected at the wall $Y=3$.
\item Fig.~\ref{fig:corridor}c: $3\times10^3$ foragers for each of five evenly spaced release sites from $Y_0=0.1$ to $1.3$ (spacing $0.3$) and for $\theta=0.1,0.15,0.2$, absorbed at the richest site $Y=0$ and at the second richest site $Y=1.5$.
\item Fig.~\ref{fig:corridor}d,e,f: nine animals with $D=0.25,0.5,1$ and $\beta=1.5,2.5,3$ ($\theta=\beta Dh$), $h=0.1$ and $b=0.7$. Arena tracks: 20 foragers with 500 decisions each, started alternately at $Y=0$ and $Y=1.5$. Channel: $400$ foragers released at $Y_0=1.5$, absorbed at $Y=0$ and reflected at $Y=3$, for at most $t=5000$. Both use $\Delta t=\tau_{\rm free}/320$. The inference is described in Appendix~\ref{app:bayes}; the prediction uses 400 posterior samples.
\end{itemize}
 
The theory of Fig.~\ref{fig:decision} uses the exact decision quantities on a grid of 400 intervals of the window. The theory of Fig.~\ref{fig:corridor} integrates Eqs.~\eqref{eq:Tdiff} and \eqref{eq:Pdiff} on a grid of 6001 points. The theory of Figs.~\ref{fig:effective}, \ref{fig:depletion} and \ref{fig:2d} solves Eq.~\eqref{eq:effective} on a grid of step $h/10$ in one dimension for Fig.~\ref{fig:effective} and Fig.~\ref{fig:mobility}a, $h/5$ in one dimension for Fig.~\ref{fig:depletion}, and $h/2$ in two dimensions for Fig.~\ref{fig:2d} and Fig.~\ref{fig:mobility}b; for Fig.~\ref{fig:depletion} the food landscape is updated with a time step of 0.1.

\section{Bayesian inference of the decision parameters}\label{app:bayes}
We infer $\theta$ and $D$ from tracks in which every decision is recorded as the position $Y_k$, the direction $s_k=\pm1$ and the duration $\tau_k$, with the step length $h$ and the landscape known. Given the position, the decisions are independent, so the likelihood is a product over cycles. The direction has the exact probability $\pi_{s_k}(Y_k;\theta,D)$ of Eq.~\eqref{eq:pi}. The duration is taken to follow a gamma law with mean $T(Y_k;\theta,D)$ of Eq.~\eqref{eq:T} and shape $3/2$, the shape of the exit time of a driftless diffusion (squared coefficient of variation $2/3$); this is a quasi-likelihood, exact for the direction and for the mean duration. Cycles at the two reflecting end sites are omitted. The posterior is evaluated on a grid of $240\times240$ values of $(\theta,D)$ with a prior uniform in $\log\theta$ and $\log D$, and credible intervals are taken from the marginals. The prediction of Fig.~\ref{fig:corridor}f is the mean time to the richest site of the exact chain of Appendix~\ref{app:corridor}, evaluated for samples from the posterior. We checked the calibration on 20 replicate datasets for each of the nine animals: the 95\% intervals contained the true values in 94.4\% of the 180 datasets for $\theta$ and 93.9\% for $D$, and the mean ratio of the posterior median to the truth was within 3\% of one for every animal. The coverage was lowest, 85\% (17 of 20), for the largest threshold, $\theta=0.3$, where the window is comparable to the distance between a valley and a peak. The simulated tracks are idealized: positions and durations are recorded without error, every decision is observed, and the step length and the landscape are known. Tracking noise, a finite frame rate, unobserved decisions and an unknown gain would widen the posterior and could bias it, and we have not tested them. 
%The Python code (\texttt{parameter\_recovery.py}) is provided with the paper.

\renewcommand{\thefigure}{S\arabic{figure}}
\setcounter{figure}{0}

\onecolumngrid
\begin{center}
\includegraphics[width=0.7\linewidth]{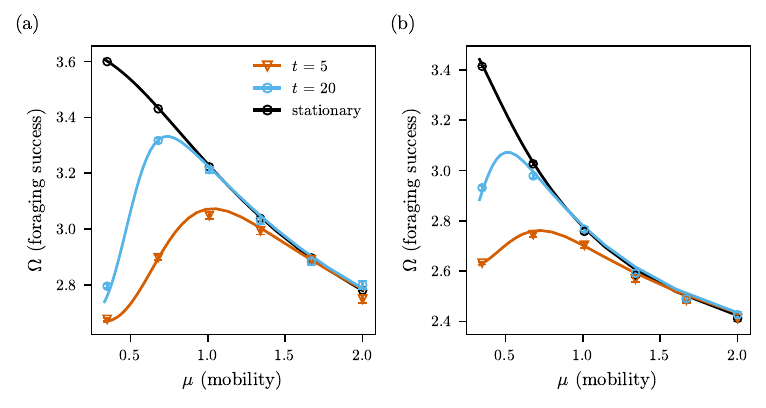}
\captionof{figure}{\textbf{Foraging success as a function of the mobility.} Foraging success $\Omega$ as a function of the mobility $\mu$ ($\theta$ scanned), (a) in one dimension (same simulations and theory as Fig.~\ref{fig:effective}) and (b) in two dimensions (same as Fig.~\ref{fig:2d}). Black: stationary value. Colors: value at two times for an animal that starts at the second peak. Lines correspond to the theory and markers to numerical simulations. Error bars are standard errors and are smaller than the markers in most cases.}
\label{fig:mobility}
\end{center}
\twocolumngrid

\bibliographystyle{apsrev4-2}
\bibliography{references}

% \clearpage

%\section{Methods}
%\subsection{A foraging environment}
%\input{sections/landscape_prepint/foraging_environment}
%\subsection{A spatial model for continuous foraging}
%\input{sections/landscape_prepint/classical_SDE}
%\subsection{Continuous foraging with evidence accumulation}
%\input{sections/landscape_prepint/evidence_SDE}
%\subsection{Metrics for assessing an agent's displacement on a food landscape}
%\input{sections/landscape_prepint/movement_metrics}

%\section{Results}
%\input{sections/landscape_prepint/results}

%\section{Appendix}
%\input{sections/landscape_prepint/supplementary}

\end{document}